\documentclass[aps,prb,reprint,superscriptaddress,floatfix,longbibliography]{revtex4-2}
\usepackage{amsmath,amssymb,graphicx}
\usepackage{newtxtext,newtxmath}
\usepackage[hidelinks]{hyperref}
\newcommand{\dtb}{Dy$_{2-x}$Ti$_{6+x}$Bi$_9$}
\newcommand{\hc}{\mu_0H_{c2}}
\newcommand{\on}{T_c^{\mathrm{onset}}}
\newcommand{\midc}{T_c^{\mathrm{mid}}}
\newcommand{\zero}{T_c^{\mathrm{zero}}}
\begin{document}
\title{Pressure-induced superconductivity in the Shurikagome compound \texorpdfstring{\dtb}{Dy2-xTi6+xBi9}}
\author{Zewei Wang}\thanks{These authors contributed equally to this work.}
\affiliation{School of Physics, Zhejiang University, Hangzhou 310027, China}
\author{Shu-Xiang Li}\thanks{These authors contributed equally to this work.}
\affiliation{School of Physics, Zhejiang University, Hangzhou 310027, China}
\author{Sheng Xu}
\email{shengxu@zjut.edu.cn}
\affiliation{School of Physics, Zhejiang University, Hangzhou 310027, China}
\affiliation{Department of Applied Physics, Zhejiang University of Technology, Hangzhou 310023, China}
\author{Yueyang Wu}
\affiliation{School of Physics, Zhejiang University, Hangzhou 310027, China}
\author{Haoran Bai}
\affiliation{School of Physics, Zhejiang University, Hangzhou 310027, China}
\author{Tianhao Li}
\affiliation{School of Physics, Zhejiang University, Hangzhou 310027, China}
\author{Zheng Li}
\affiliation{School of Physics, Zhejiang University, Hangzhou 310027, China}
\author{Jun-Jian Mi}
\affiliation{School of Physics, Zhejiang University, Hangzhou 310027, China}
\author{Qian Tao}
\affiliation{School of Physics, Zhejiang University, Hangzhou 310027, China}
\author{Guanghan Cao}
\affiliation{School of Physics, Zhejiang University, Hangzhou 310027, China}
\author{Zhu-An Xu}
\email{zhuan@zju.edu.cn}
\affiliation{School of Physics, Zhejiang University, Hangzhou 310027, China}
\affiliation{Collaborative Innovation Center of Advanced Microstructures, Nanjing University, Nanjing 210093, China}
\affiliation{Hefei National Laboratory, Hefei 230088, China}
\date{\today}
\begin{abstract}
We report the discovery of pressure-induced superconductivity in a
shurikagome lattice compound \dtb{}. The superconducting
transition in resistance with a maxium $T_c$ of about 7 K is
observed under pressures up to 28~GPa. However, the Ginzburg
Landau (GL) fits to the field-dependent resistive transitions
reveal two distinct upper critical fields. The smaller upper
critical field may stem from the pressure-induced
superconductivity of Bi impurity phase. The larger one
substantially exceeds that of the Bi impurity, suggesting a
possible intrinsic bulk superconductivity induced by pressure in
\dtb{}. The mechanism of bulk superconductivity of the shurikagome
lattice compound is worth further investigation.
\end{abstract}
\maketitle

\section{Introduction}
The kagome lattice, formed by corner-sharing triangles, has attracted much attention in recent years~\cite{4,5}. Its geometry gives rise to Dirac points, flat bands, and van Hove singularities~\cite{4,5,6,7}, motivating the search for topological kagome magnets and superconductors~\cite{4,5}. For instance, the kagome magnets Fe$_3$Sn$_2$ and Co$_3$Sn$_2$S$_2$ host massive Dirac fermions and magnetic Weyl points, respectively~\cite{9,10}. In FeGe, an unconventional charge density wave (CDW) develops deep within the antiferromagnetic phase~\cite{11}. In the kagome metal CeRu$_2$, superconductivity has been studied in connection with weak magnetism~\cite{13,matthias1958ferromagnetic}.

High pressure offers a clean route to tune lattice structures and electronic instabilities, such as spin/charge density waves and superconductivity, without introducing chemical disorder.
The vanadium-based kagome family $A$V$_3$Sb$_5$ ($A$ = K, Rb, Cs) has garnered significant attention due to the emergence of an unconventional CDW near 95~K in CsV$_3$Sb$_5$, superconductivity below 2.5~K, and other correlated electronic phases~\cite{Zhao2021_CascadeCorrelatedElectronStates,Tan2021_CDW_SuperconductingKagomeMetals,Ortiz2019_NewKagomePrototype,Kang2023_ChargeOrderLandscape}.
Upon applied pressure, the superconducting state in CsV$_3$Sb$_5$ evolves into a distinctive double-dome structure with an enhanced transition temperature ($T_c$), while the CDW order is suppressed around 2~GPa~\cite{Chen2021_SuperconductingDomeHighPressure}.
The CDW phase in $A$V$_3$Sb$_5$ is intricate, characterized by rotational symmetry breaking from $C_6$ to $C_2$ (electronic nematicity)~\cite{Li2022_RotationSymmetryBreaking,Li2023_QuasiParticlesHighTemperaturePhase,Nie2022_CDW_NematicityKagomeSC} and accumulating evidence of time-reversal symmetry breaking (TRSB)~\cite{Graham2024_TimeReversalStudy}.
The chiral charge order and local magnetic fields have been reported via scanning tunneling microscopy (STM) and muon spin spectroscopy ($\mu$SR), respectively~\cite{Jiang2021_UnconventionalChiralChargeOrder,Feng2021_ChiralFluxPhase,Mielke2022_TimeReversalSymmetryBreaking}.  However, the origin of TRSB in the CDW phase remains under debate \cite{Saykin2023_PolarKerrEffect}.
Besides these long-range orders, a short-range pair-density wave (PDW) has also been detected in CsV$_3$Sb$_5$~\cite{Chen2021_RotonPairDensityWave,Nie2022_CDW_NematicityKagomeSC}.
In contrast, within the related $R$V$_6$Sn$_6$ ($R$ = Sc, Y, or rare earth) series, ScV$_6$Sn$_6$ exhibits a CDW transition (at 92~K)~\cite{arachchige2022charge}, but no superconductivity was detected when the CDW is suppressed under high pressure \cite{yi2024tuning}.

\begin{figure*}[t]
\centering
\includegraphics[width=.9\textwidth]{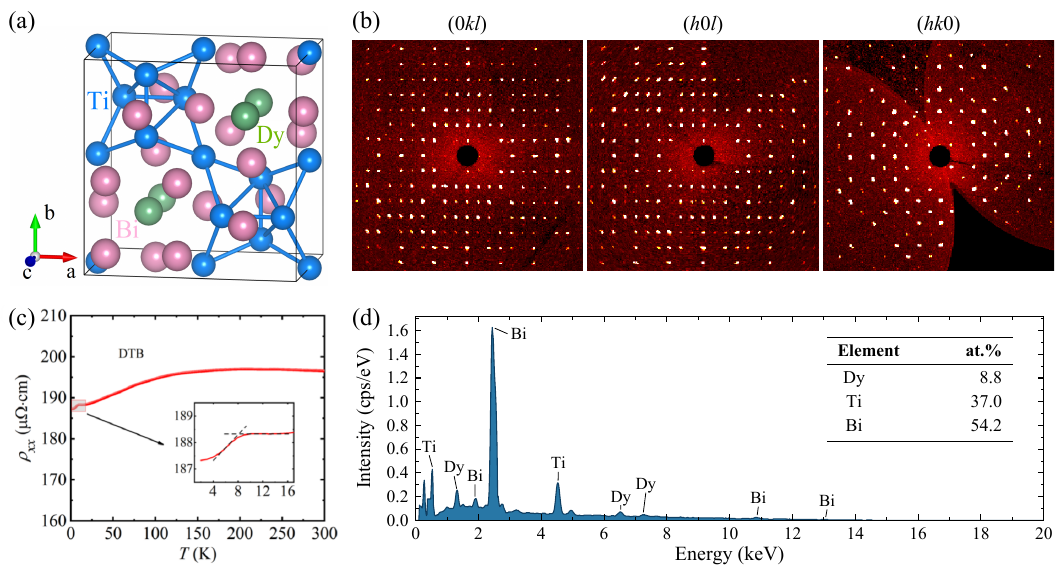}
\caption{Ambient-pressure characterization of \dtb. (a) Crystal structure schematic illustration of \dtb. Blue, green, and pink spheres denote Ti, Dy, and Bi, respectively. (b) The \((0kl)\), \((h0l)\), and \((hk0)\) reciprocal-lattice planes of DTB. (c) Temperature dependence of the resistivity $\rho_{xx}$. The inset highlights the anomaly due to the antiferromagnetic transition. Dashed lines indicate the construction used to estimate $T_{\mathrm N}$. (d) Energy-dispersive x-ray spectrum and elemental concentrations.}
\label{fig:xtal}
\end{figure*}

The rare-earth titanium bismuthides provide a way to examine how modifications of the kagome network affect these electronic states. While the lighter rare earths form layered $R$Ti$_3$Bi$_4$ compounds~\cite{ortiz2023evolution}, the heavier members form the $R_{2-x}$Ti$_{6+x}$Bi$_9$ family. The latter features a three-dimensional variant of the corner-sharing network, termed the shurikagome lattice.~\cite{ortiz2024intricate}. The first principal calculations reveal that the band structure  of the shurikagome lattice is also featured with Dirac crossings and partially flat bands~\cite{ortiz2024intricate}.

In this work, we investigate the effect of pressure on the antiferromagnetic shurikagome compound \dtb{} (DTB) through electrical transport measurements up to 28~GPa. A superconducting transition first emerges at 2.37~GPa with \(T_c^{\mathrm{onset}}=6.77\)~K and persists up to the highest measured pressure of 28.00~GPa. Upon further compression, a kind of reentrant resistive transition is observed near \(T_c\). A careful analysis of the field-dependent resistive transitions reveals two distinct upper critical fields. The smaller one is comparable to that reported for elemental Bi under pressure\cite{LiBi}, whereas the larger one substantially exceeds that of Bi, suggesting that the latter may originate from intrinsic superconductivity in DTB.

\section{Experimental details}

Single crystals of DTB were grown by the Bi self-flux method. High-purity Dy ingot (99.99 \%), Ti powder (99.99 \%) and Bi particle (99.99 \%) were mixed in an alumina crucible with a molar ratio of 2: 3: 20, then sealed in a quartz ampoule under high vacuum. The ampoule was heated to 1050 $^{\circ}$C at 1 $^{\circ}$C/min, held for 20 h, followed by slow cooling to 540 $^{\circ}$ C at 3 $^{\circ}$C/h, and centrifuged to remove extra flux of Bi. High quality crystals with typical dimensions of 5×5×5 mm$^3$ were obtained, which can be mechanically exfoliated along the $c$ axis.
The crystal structure was determined by single-crystal X-ray diffraction (Bruker D8 Venture, Mo K\(_{\alpha}\) radiation) and refined using the GSAS-II software.

Electrical transport measurements were performed in a Quantum Design physical property measurement system (QD-PPMS) equipped with an Electrical Transport Option (ETO) module. High pressure electrical transport measurements were performed in a Diamond Anvil Cell (DAC). A 200 $\mu$m×200 $\mu$m Dy\(_{2-x}\)Ti\(_{6+x}\)Bi\(_9\)
sample is placed in the sample cavity at the center of the BeCu disc. Four platinum sheet electrodes were touched to the
corner of sample for the resistance measurements with the van der Pauw method. NaCl is used as a pressure transmitting medium and the pressure applied to the sample was determined by the ruby luminescence method. 


We define $\on$, $\midc$ as the temperatures at which the resistance drops to 90 \% and 50 \% of the normal-state resistance $R_n$, respectively. $\zero$ is defined as the temperature at which the resistance reaches zero. The normal-state resistance \(R_n\) is determined immediately before the superconducting transition upon cooling. The 90 \% criterion is used to determine the upper critical field \(\mu_0H_{c2}\).

\begin{figure}[t]
\centering
\includegraphics[width=\columnwidth]{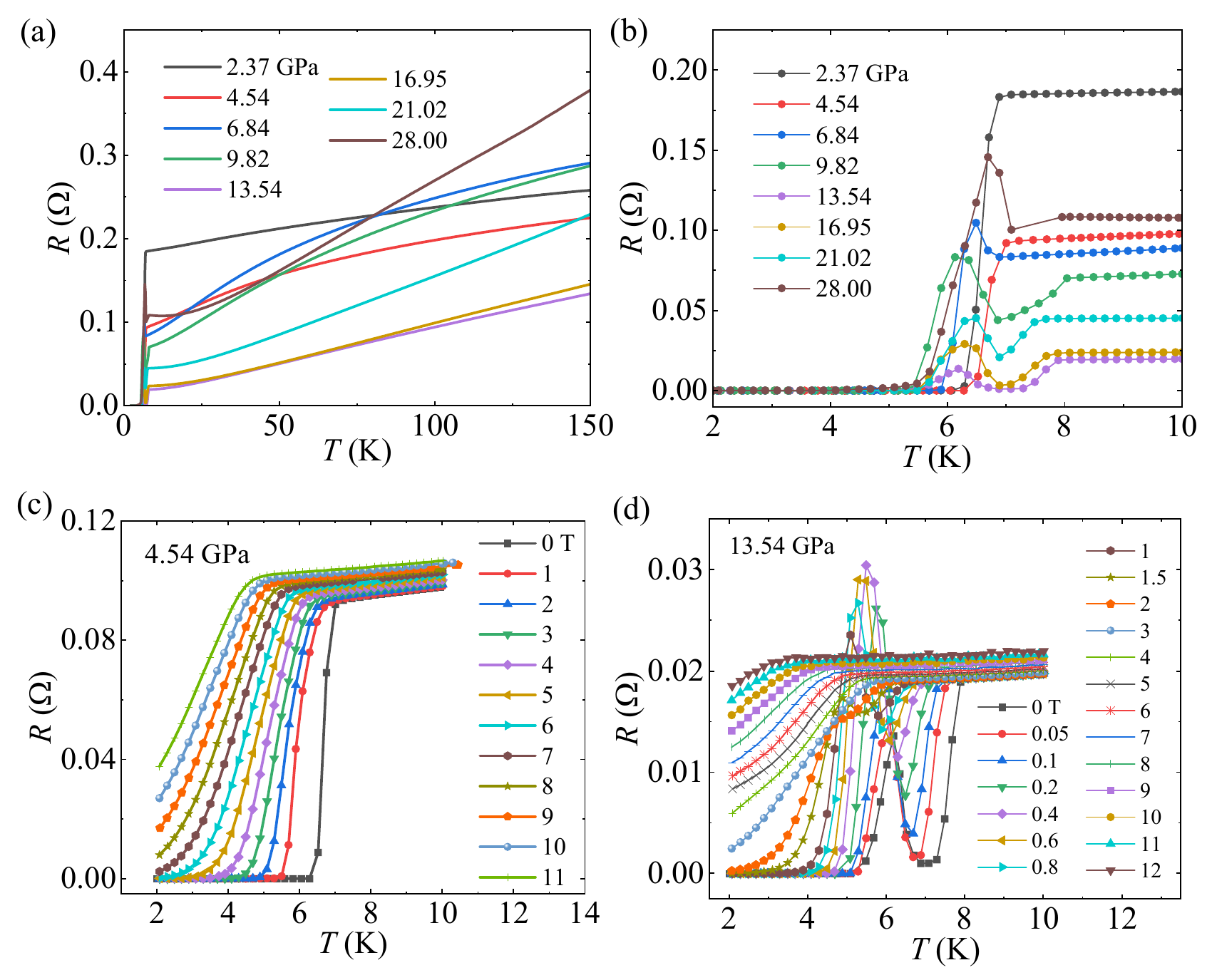}
\caption{Temperature dependence of resistance under different pressure and magnetic field. (a) Zero-field \(R(T)\) at selected pressures from 2.37 to 28.00~GPa. (b) Enlarged view of the zero-field \(R(T)\) curves between 2 and 10~K. Several curves exhibit a peak within the resistive transition. (c), (d) \(R(T)\) under various magnetic fields at 4.54 and 13.54~GPa, respectively.}
\label{fig:rt}
\end{figure}

\section{Results and discussion}
Figure~\ref{fig:xtal}(a) shows a schematic illustration of the tetragonal shurikagome crystal structure of DTB. The Ti network forms the characteristic four-bladed motifs of the $P4/nmm$ structure~\cite{ortiz2024intricate}. The reciprocal-lattice planes in Fig.~\ref{fig:xtal}(b) exhibit well-resolved diffraction spots. The ambient-pressure lattice parameters are $a=b=10.420$~{\AA} and $c=7.598$~{\AA}. Energy-dispersive X-ray spectroscopy (EDS) revealed a deviation from the ideal stoichiometry. The composition is estimated to be Dy\(_{2-x}\)Ti\(_{6+x}\)Bi\(_9\) with \(x \approx 0.5\). This deviation can be attributed to the partial substitution of Ti for Dy at the rare-earth sites, as previously reported in shurikagome compounds \cite{ortiz2024intricate}. 

Under ambient pressure, the resistivity varies by less than 5 \% between 2 and 300~K [Fig.~\ref{fig:xtal}(c)]. Upon cooling, $\rho_{xx}$ passes through a broad maximum near 200~K and decreases gradually from about 197 to 188~$\mu\Omega$\,cm. The inset reveals a distinct anomaly in \(\rho_{xx}\) at \(T_{\mathrm N}\simeq 8\)~K. This anomaly is consistent with reduced spin-disorder scattering upon antiferromagnetic ordering. The resistivity remains finite down to the lowest measured temperature.

Figure~\ref{fig:rt} presents the electrical transport properties of DTB under various pressures and magnetic fields. As shown in Fig.~\ref{fig:rt}(a), DTB exhibits metallic behavior at all investigated pressures. At 10~K, the normal-state resistance displays a nonmonotonic pressure dependence, initially decreasing with increasing pressure, reaching a minimum at 13.54~GPa, and subsequently increasing upon further compression. The small anomaly seen under ambient pressure cannot be followed unambiguously once the superconducting drop appears in the same temperature range. One possible explanation is that pressure suppresses \(T_{\mathrm N}\) below \(T_c\), thereby obscuring the antiferromagnetic anomaly in the superconducting state.

Figure~\ref{fig:rt}(b) shows an enlarged view of the low-temperature resistive transitions. At 2.37~GPa, the resistance drops sharply, with \(\on=6.77\)~K, \(\midc=6.57\)~K, and \(\zero=6.22\)~K. Upon increasing pressure to 4.54~GPa, \(\on\) and \(\zero\) rise slightly to 6.92 and 6.31~K, respectively. At 6.84~GPa, an anomalous upturn in resistance appears near \(\on\). Upon further compression to 9.82~GPa, this anomaly evolves into two distinguishable resistive transitions. Upon cooling, the resistance initially drops at approximately 8~K, followed by a reentrant upturn before eventually reaching zero at a lower temperature. This reentrant behavior persists up to 28.00~GPa. 
The higher-temperature transition may be associated with superconductivity in elemental Bi, possibly precipitated from the sample under pressure.

To further investigate the superconducting properties of DTB, we measured the temperature dependence of resistance under various magnetic fields at 4.54 and 13.54 GPa, as shown in Figs. 2(c) and 2(d), respectively. At 4.54 GPa, the superconducting transition gradually shifts toward lower temperatures and broadens with increasing magnetic field. A pronounced resistance drop remains observable even at 11 T. In contrast, at 13.54 GPa, the higher-temperature superconducting transition is rapidly suppressed by relatively weak magnetic fields, whereas the lower-temperature transition exhibits a much weaker field dependence. Meanwhile, the anomalous resistance peak gradually disappears at higher magnetic fields. These distinct field dependences suggest the presence of two superconducting components with different upper critical fields.

\begin{figure}[t]
\centering
\includegraphics[width=\columnwidth]{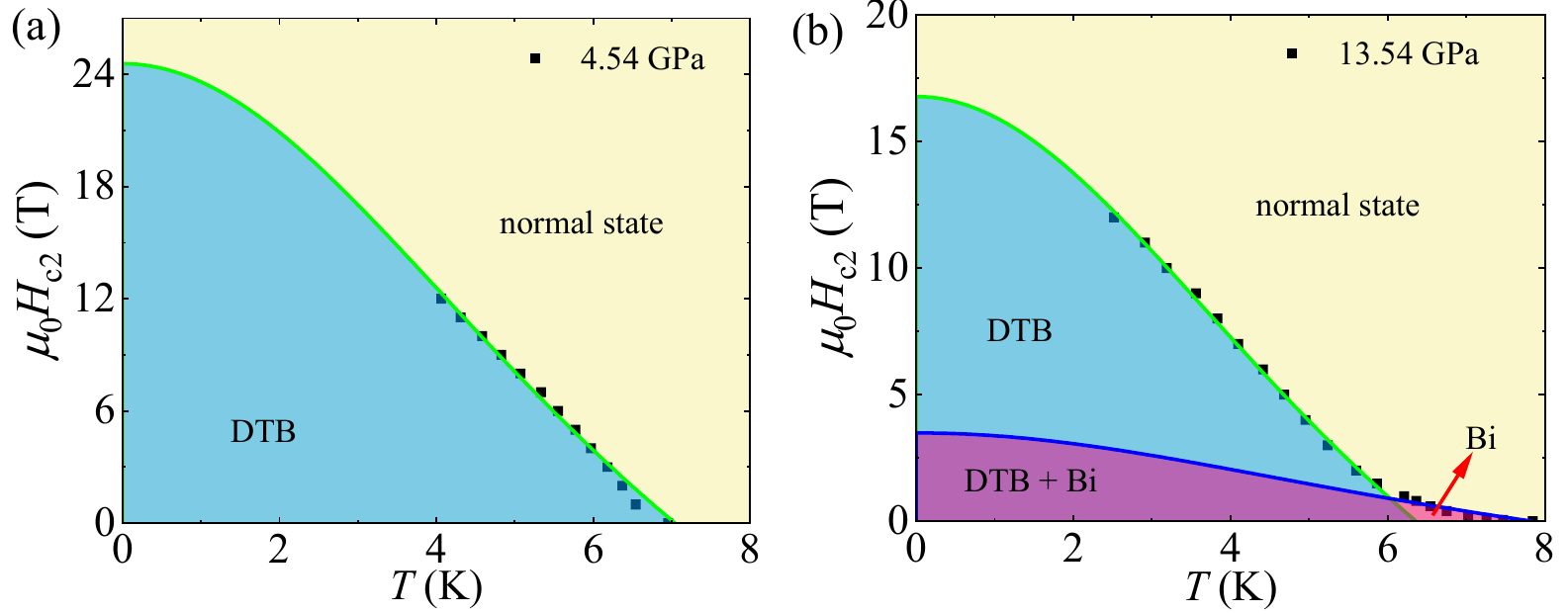}
\caption{Field--temperature diagrams at (a) 4.54 and (b) 13.54~GPa. The black squares denotes the upper critical fields determined at $0.9R_n$. Green and blue curves are fits to Eq.~(\ref{eq:gl}). The region marked DTB + Bi lies below both fitted curves.}
\label{fig:field}
\end{figure}

We parameterize the resistive transition curves in Fig.~\ref{fig:field} using the Ginzburg--Landau interpolation
\begin{equation}
\hc(T)=\hc(0)\frac{1-(T/T_c)^2}{1+(T/T_c)^2}.
\label{eq:gl}
\end{equation}
At 4.54~GPa, a single curve describes the main trend and gives $\hc(0)\approx24.5$~T. This estimate exceeds the weak-coupling Pauli field $\mu_0H_{\mathrm P}\simeq(1.84~\mathrm{T/K})T_c\approx13$~T~\cite{clogston1962upper}. The fitted field is more than twice the highest field applied at this pressure.
At 13.54~GPa, the low-field data deviate systematically from the extrapolation of the high-field branch [Fig.~\ref{fig:field}(b)]. Separate fits give a lower field scale of approximately 3.5~T with a zero-field intercept near 7.8~K and a higher field scale of approximately 17~T with an intercept near 6.6~K. Consequently, the higher-\(T_c\) branch is more readily suppressed by a magnetic field and may originate from superconductivity in elemental Bi precipitated from the host lattice under pressure. In contrast, the lower-\(T_c\) branch exhibits an upper critical field substantially exceeding that of elemental Bi, suggesting that it may correspond to intrinsic superconductivity in DTB. The shaded overlap in Fig.~\ref{fig:field}(b) denotes the region in which both phases may be superconducting.

\begin{figure}[t]
\centering
\includegraphics[width=\columnwidth]{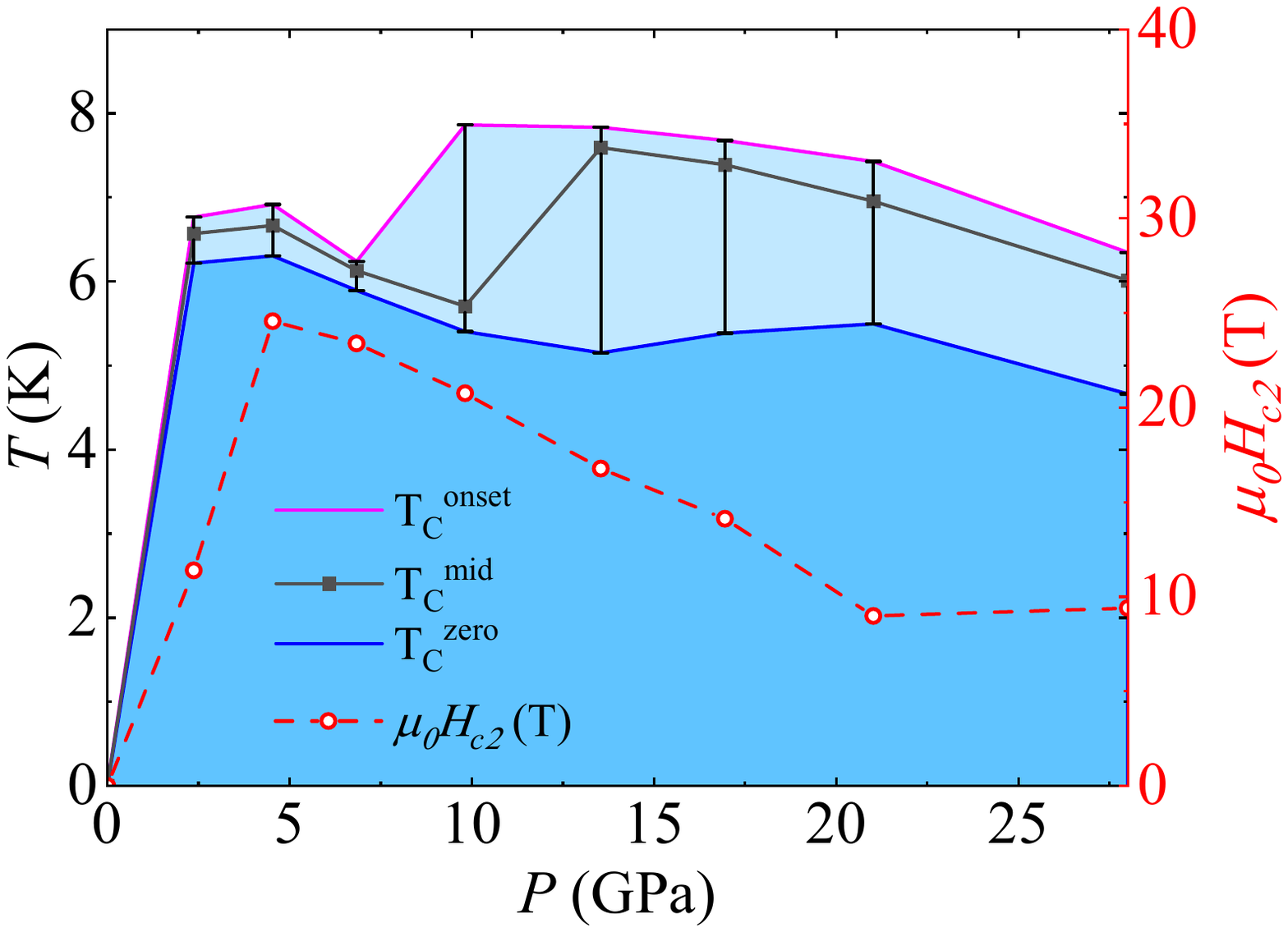}
\caption{Pressure dependence of the resistive transition temperatures (left axis) and extrapolated \(\mu_0H_{c2}(0)\) (right axis). Magenta, gray, and blue denote \(T_c^{\mathrm{onset}}\) (90 \% \(R_n\)), \(T_c^{\mathrm{mid}}\) (50 \% \(R_n\)), and \(T_c^{\mathrm{zero}}\) (zero resistance), respectively. Vertical bars span the transition width. Red open circles show the extrapolated \(\mu_0H_{c2}(0)\) of the single resolved branch or the larger of the two extrapolated values when two branches are resolved.}
\label{fig:phase}
\end{figure}

Figure~\ref{fig:phase} presents the temperature--pressure (\(T_c\)--\(P\)) phase diagram of DTB, together with the pressure dependence of the extrapolated upper critical field \(\hc(0)\). With increasing pressure, \(\on\) initially increases to a local maximum of 6.92~K at 4.54~GPa, followed by a decrease to 6.24~K at 6.84~GPa. Upon further compression, \(\on\) rises again to its maximum value of 7.86~K at 9.82~GPa and subsequently decreases gradually to 6.35~K at 28.00~GPa. In contrast, both \(\zero\) and \(\hc(0)\) reach their maximum values at 4.54~GPa and exhibit an overall decreasing trend upon further compression. The difference between $\on$ and $\zero$ reaches 2.68~K at 13.54~GPa and remains appreciable at 28~GPa, where the two temperatures are 6.35 and 4.66~K, respectively.

As shown in Fig.~\ref{fig:phase}, the pressure dependence of \(\on\) resembles that reported for elemental Bi under pressure~\cite{LiBi}. However, the extrapolated \(\hc(0)\) substantially exceeds that of Bi. Moreover, two distinct superconducting branches can be resolved under certain pressures. The higher-\(T_c\) branch with a smaller \(\hc(0)\) may originate from superconductivity in elemental Bi, whereas the lower-\(T_c\) branch with a substantially larger \(\hc(0)\) may reflect intrinsic superconductivity in DTB. The mechanism of bulk superconductivity of the shurikagome lattice compound is worth further investigation.


\section{Conclusion}
In summary, we have observed pressure-induced superconductivity in the shurikagome compound \dtb{} through electrical transport measurements up to 28~GPa. The extrapolated upper critical field reaches approximately 24.5~T at 4.54~GPa, substantially exceeding that reported for elemental Bi. At 13.54~GPa, two distinct superconducting branches with extrapolated upper critical fields of approximately 17~T and 3.5~T are resolved. The smaller value is consistent with that of elemental Bi, whereas the significantly larger value suggests possible intrinsic superconductivity in \dtb{}. However, the contribution from residual Bi complicates the determination of the intrinsic \(T_c\). Further experimental investigations are required to establish the intrinsic superconducting transition temperature of \dtb{} under pressure.

\begin{acknowledgments}
This work was supported by the CAS Superconducting Research
Project (Grant No. SCZX-0101), the National Natural Science
Foundation of China (Grant No. 12574177, 12204410), the Natural
Science Foundation of Zhejiang Province (LMS25A040002),  and the
Interdisciplinary program of Wuhan National High Magnetic Field
Center (Grant No. WHMFC2025015), Huazhong University of Science
and Technology.
\end{acknowledgments}
\bibliography{ref}
\end{document}